\documentclass[prx, notitlepage, twocolumn, nofootinbib, superscriptaddress]{revtex4}
\usepackage[colorlinks=true,citecolor=blue,linkcolor=blue]{hyperref}
\usepackage{graphicx}
\usepackage{color}
\usepackage{dcolumn}
\usepackage{bm}
\usepackage{mathrsfs}
\usepackage{amsmath}
\usepackage{amssymb}
\usepackage{amsthm}
\usepackage{amsfonts}
\usepackage{enumerate}
\usepackage{latexsym}
\usepackage{hyperref}
\usepackage{centernot}
\usepackage{multirow}
\usepackage{booktabs}
\usepackage{float}
\usepackage{multibib}
\newcites{M}{Methods References}
\begin{document}

\title{Magnetic Structures Database for Two-Dimensional Materials: Symmetry-Aided Magnetic Structure Generation and High-Throughput Calculations}
\date{\today }
\author{Dingwen Zhang}
\thanks{These authors contributed equally to this work.}
\affiliation{National Laboratory of Solid State Microstructures and School of Physics,
Nanjing University, Nanjing 210093, China}
\affiliation{Collaborative Innovation Center of Advanced Microstructures, Nanjing
University, Nanjing 210093, China}
\author{Hanjing Zhou}
\thanks{These authors contributed equally to this work.}
\affiliation{National Laboratory of Solid State Microstructures and School of Physics,
Nanjing University, Nanjing 210093, China}
\affiliation{Collaborative Innovation Center of Advanced Microstructures, Nanjing
University, Nanjing 210093, China}
\author{Yuxuan Mu}
\thanks{These authors contributed equally to this work.}
\affiliation{National Laboratory of Solid State Microstructures and School of Physics,
Nanjing University, Nanjing 210093, China}
\affiliation{Collaborative Innovation Center of Advanced Microstructures, Nanjing
University, Nanjing 210093, China}
\author{Erjun Kan}
\affiliation{MIIT Key Laboratory of Semiconductor Microstructure and Quantum Sensing, Nanjing University of Science and Technology, Nanjing, Jiangsu 210037, People's Republic of China}
\author{Chun-Gang Duan}
\affiliation{Key Laboratory of Polar Materials and Devices, Ministry of Education, East China Normal University, Shanghai 200241, China}
\affiliation{Shanghai Center of Brain-inspired Intelligent Materials and Devices, East China Normal University, Shanghai 200241, China}
\author{Di Wang}
\thanks{The corresponding author: diwang0214@nju.edu.cn.}
\affiliation{National Laboratory of Solid State Microstructures and School of Physics,
Nanjing University, Nanjing 210093, China}
\affiliation{Collaborative Innovation Center of Advanced Microstructures, Nanjing
University, Nanjing 210093, China}
\author{Huimei Liu}
\thanks{The corresponding author: huimeiliu@nju.edu.cn.}
\affiliation{National Laboratory of Solid State Microstructures and School of Physics,
Nanjing University, Nanjing 210093, China}
\affiliation{Collaborative Innovation Center of Advanced Microstructures, Nanjing
University, Nanjing 210093, China}
\author{Xin-Gao Gong}
\affiliation{Key Laboratory of Computational Physical Sciences (Ministry of Education), Institute of Computational Physical Sciences,
and Department of Physics, Fudan University, Shanghai 200433, China}
\affiliation{Hefei National Laboratory, Hefei 230088, China}
\author{Xiangang Wan}
\thanks{The corresponding author: xgwan@nju.edu.cn.}
\affiliation{National Laboratory of Solid State Microstructures and School of Physics,
Nanjing University, Nanjing 210093, China}
\affiliation{Collaborative Innovation Center of Advanced Microstructures, Nanjing
University, Nanjing 210093, China}
\affiliation{Hefei National Laboratory, Hefei 230088, China}
\affiliation{Jiangsu Physical Science Research Center, Nanjing University, Nanjing
210093, China}

\begin{abstract}
Two-dimensional (2D) magnets offer a platform for exploring emergent quantum phenomena and developing atomically thin devices. Many of these phenomena and functionalities depend on microscopic magnetic structures and the resulting magnetic symmetries, yet such structures have been experimentally established for only a few dozen 2D materials, hindering the systematic discovery of functional magnets. To address this limitation, we construct a magnetic structures database for 2D materials using our recently developed candidate generation method based on Landau phase-transition theory and irreducible representation analysis. The method uses maximal magnetic subgroups and the high-symmetry-direction approximation, achieving 90\% coverage of experimental magnetic structures in a three-dimensional benchmark of four high-symmetry crystal systems. We apply this method to 19,815 crystal structures selected from five major 2D materials databases (C2DB, MC2D, 2DMatPedia, JARVIS, and BiDB), generating $\sim$30 candidate magnetic structures per material on average. Through high-throughput first-principles calculations at three Hubbard $U$ values ($U=0$, $U_{\mathrm{lr}}/2$ and $U_{\mathrm{lr}}$), with $U_{\mathrm{lr}}$ determined for each material using the linear-response approach, we identify 5,855 magnetic materials and construct the Magnetic Structures Database for Two-Dimensional Materials (MSD2D). 
The database enables systematic searches for functional materials. We identify 526 magnetic topological materials, including 175 Chern insulator candidates, 16 of which have band gaps $>20$ meV. We also identify 507 unconventional magnets, including 171 altermagnets and 296 odd-parity magnets. These results establish MSD2D as a platform for investigating 2D magnetism and discovering functional magnetic materials.
\end{abstract}

\maketitle

\section*{Introduction}


2D materials offer a versatile platform for engineering novel functionalities at the atomic thin limit. Magnetism further enriches these opportunities, opening avenues for spintronic, magnonic and quantum devices \cite{review-nature,review-science,review-rmp,review-nrp,review-nn,review-acs}. The functionalities depend on the microscopic magnetic structure---the spatial arrangement and orientation of magnetic moments---which determines the magnetic symmetry and constrains electronic, optical and spin-dependent responses \cite{CrI3-SHG,CrI3-MTJ1,CrI3-MTJ2}. The discovery of functional 2D magnets therefore requires not only identifying magnetic materials but also determining their magnetic structures and associated symmetries.

Experimentally, magnetic structures can be probed using various techniques, while neutron diffraction being the primary method for resolving the spatial arrangement and orientation of magnetic moments in bulk materials \cite{neutron}. However, determining magnetic structures remains challenging even in bulk materials, as reflected by the disparity between the hundreds of thousands of crystal structures recorded in the Inorganic Crystal Structure Database (ICSD) \cite{ICSD} and the approximately 2,000 experimentally determined magnetic structures in MAGNDATA \cite{magndata}. This challenge is even more pronounced in 2D materials, where the small scattering volume severely limits the applicability of neutron diffraction \cite{review-rmp,review-nrp}. Investigations of 2D magnetism therefore rely extensively on optical \cite{CrI3,CrGeTe3,Fe3GeTe2,CrI3-SHG,SHG-CrSBr}, electrical-transport \cite{CrI3-MTJ1,CrI3-MTJ2,NiPS3-transport} and scanning-probe techniques \cite{CrI3-scanning,CrBr3-scanning,CrSBr-STM}. Although these techniques have enabled the observation of magnetic order and provided valuable information on magnetic symmetry and magnetic-moment orientations, the complete microscopic magnetic structures often remain undetermined. These experimental challenges underscore the importance of theoretical predictions of magnetic structures in 2D materials.


Theoretical prediction of magnetic structures generally involves two steps: generating candidate magnetic structures and comparing their total energies using first-principles calculations. The first step is particularly challenging because the number of possible magnetic configurations is in principle infinite. A judicious selection of a finite set of initial magnetic configurations is therefore crucial. Along these lines, several high-throughput studies have explored 2D magnetism by comparing ferromagnetic (FM) states with selected collinear antiferromagnetic (AFM) configurations \cite{2Ddatabase1,2Ddatabase2,2Ddatabase3,2Ddatabase4}, while spin-spiral calculations have extended searches to noncollinear magnetic orders in relatively simple systems \cite{2Ddatabase5}. Despite these advances, the range of magnetic configurations considered remains limited, and the true magnetic ground state may be absent from the initial candidate set. In such cases, even highly accurate first-principles calculations may fail to recover the correct magnetic structure. The central challenge is therefore to generate candidate sets with high coverage of actual magnetic structures while keeping them sufficiently compact to enable high-throughput calculations for tens of thousands of 2D materials. Symmetry provides a natural starting point for addressing this challenge.


Several recent studies have developed symmetry-aided
methods for generating candidate magnetic
structures~\cite{magstr3D,magstr1,magstr2}.
Two of these studies proposed approaches based on
oriented spin space groups~\cite{magstr1,magstr2},
but neither established a database of predicted
magnetic structures.
Our method is different from these approaches and
is based on Landau phase-transition theory and
magnetic space groups (MSGs)~\cite{magstr3D}.
We further combined our method with high-throughput
first-principles calculations to establish a magnetic
structures database for 5,055 three-dimensional (3D)
materials~\cite{magstr3D}.
Our method is rooted in the fact that most magnetic phase 
transitions are continuous and can be described within the 
Landau framework~\cite{Authier}. Within this framework, a continuous magnetic phase transition is driven by the instability of a single irreducible representation (irrep) of the parent space group. Our statistical analysis of MAGNDATA further supports this description, showing that 91\% of the magnetic structures considered are compatible with a single-irrep description \cite{magstr3D}. In addition, 96\% of these magnetic structures have propagation vectors at high-symmetry points of the Brillouin zone \cite{magstr3D}. We therefore construct candidate magnetic structures within individual irreps at high-symmetry propagation vectors and constrain the remaining degrees of freedom using irrep-compatible maximal magnetic subgroups and the high-symmetry-direction approximation. In a benchmark against 1,043 experimentally determined magnetic structures, the theoretical initial magnetic
structures include the experimental magnetic
structures for 90\% of the materials in the four
high-symmetry crystal systems, with approximately 51 candidates per material on average \cite{magstr3D}.

Encouraged by its excellent performance in the 3D benchmark, we employ this well-validated theoretical framework to construct a magnetic structures database for 2D materials. For 19,815 crystal structures selected from five major 2D materials databases (C2DB, MC2D, 2DMatPedia, JARVIS and BiDB) \cite{C2DB,MC2D,2DMatPedia,JARVIS,BiDB}, we generate approximately 30 candidate magnetic structures per material on average. To assess the sensitivity of the predicted magnetic structures to electronic correlations and their robustness against the choice of Hubbard $U$, we perform high-throughput first-principles calculations at three values ($U=0$, $U_{\mathrm{lr}}/2$ and $U_{\mathrm{lr}}$), where $U_{\mathrm{lr}}$ is determined for each material using the linear-response approach. We identify 5,855 magnetic materials and establish the Magnetic Structures Database for Two-Dimensional Materials (MSD2D). Freely accessible at \url{https://magdatabase.nju.edu.cn}, MSD2D provides crystal and magnetic structures, magnetic propagation vectors, magnetic space groups, material-specific Hubbard parameters, relative energies and electronic band structures. Using the predicted magnetic structures, we systematically search for functional materials and identify 526 magnetic topological materials, including 175 Chern insulator candidates, as well as 507 unconventional magnets, including 171 altermagnets and 296 odd-parity magnets. MSD2D thus provides a foundation for systematic investigations of 2D magnetism and the discovery of functional magnetic materials.

\section*{The Magnetic Structures Database for Two-Dimensional Materials (MSD2D)}

We construct MSD2D in two stages: generating candidate
magnetic structures using our symmetry-aided method and
identifying the predicted ground-state magnetic structures
through first-principles total-energy comparisons with
material-specific Hubbard parameters.
Both stages are described below.

\subsection{Generation of candidate magnetic structures}
\begin{figure*}[htbp]
\centering
\includegraphics[width=0.98\textwidth]{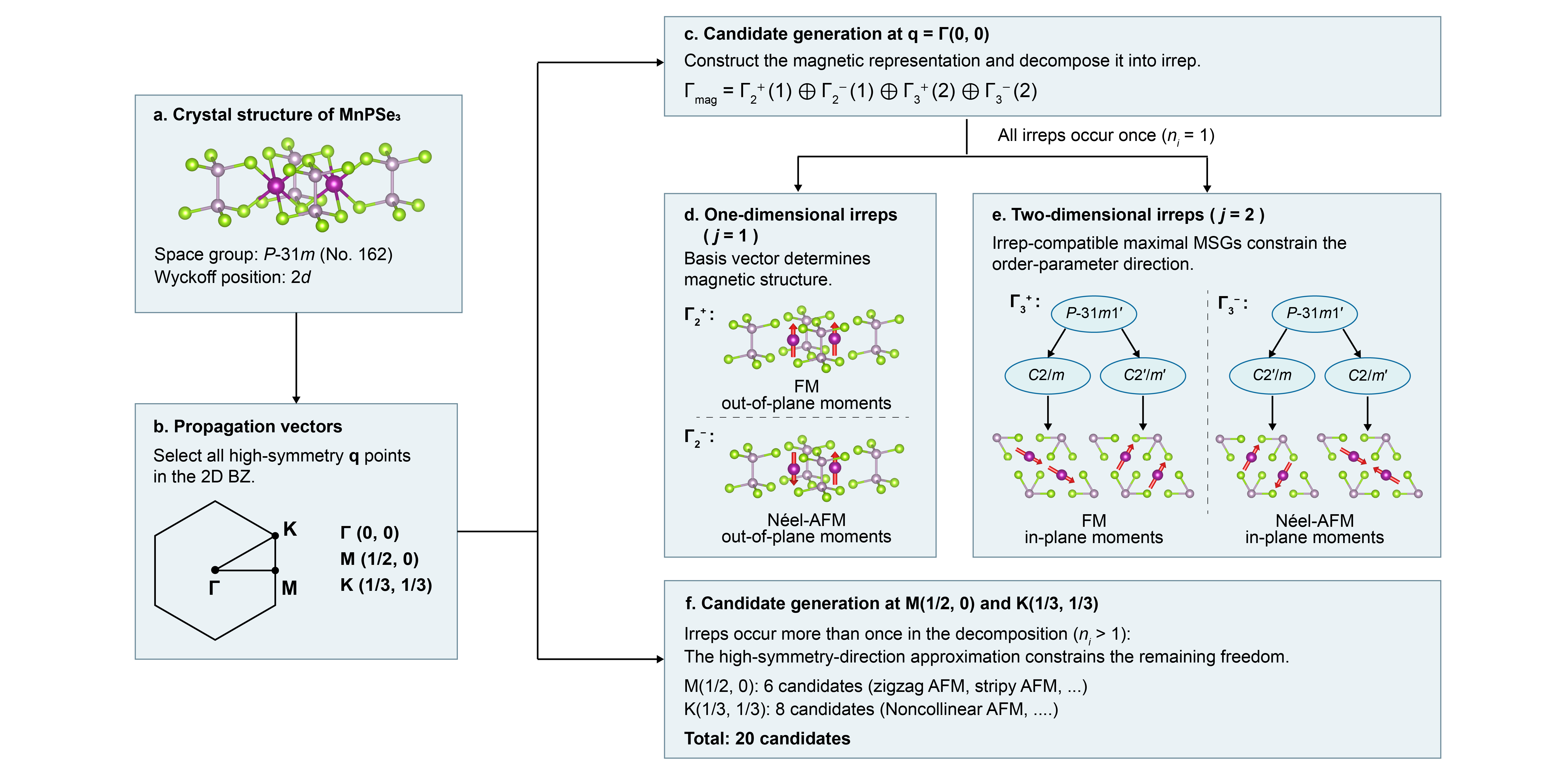}
\caption{
\textbf{Generation of candidate magnetic structures.}
The procedure is illustrated for monolayer MnPSe$_3$. Here, $n_i$ and $j$ denote the multiplicity and dimension of an irrep, respectively.}
\label{fig:method}
\end{figure*}

We illustrate the application of the symmetry-aided 
candidate-generation method developed in Ref.~\cite{magstr3D} 
to 2D magnetic materials using the MnPSe$_3$ monolayer as an example. MnPSe$_3$ monolayer exhibits easy-plane N\'eel antiferromagnetism, as revealed by spatially resolved second-harmonic generation measurements \cite{MnPSe3}.  Its parent monolayer structure belongs to space group $P\bar{3}1m$ (No.~162), with Mn ions occupying the Wyckoff position $2d$ (Fig.~\ref{fig:method}\textbf{a}) \cite{MnPSe3}.

As discussed above, we focus on propagation vectors at high-symmetry points of the Brillouin zone. For MnPSe$_3$ monolayer, these are $\Gamma(0,0)$, $\mathrm M(1/2,0)$ and $\mathrm K(1/3,1/3)$ (Fig.~\ref{fig:method}\textbf{b}). We first illustrate the construction procedure for $\mathbf{q}=\Gamma(0,0)$, while its extension to other propagation vectors is straightforward \cite{magstr3D}, as detailed in Sec.~I~C of the Supplementary Information~\cite{SM}.

At $\mathbf{q}=\Gamma(0,0)$, we use the six magnetic-moment
components of the two Mn ions in the primitive cell as a
basis to construct the magnetic representation. We then decompose it into irreducible representations as
$\Gamma_{\mathrm{mag}}=\sum_i n_i\Gamma_i(j)$,
where $\Gamma_i(j)$ denotes the $i$th irrep of dimension
$j$, and $n_i$ is its multiplicity in the magnetic
representation. For MnPSe$_3$ monolayer, this decomposition yields $\Gamma_{\mathrm{mag}}=\Gamma_2^{+}(1)\oplus\Gamma_2^{-}(1)\oplus\Gamma_3^{+}(2)\oplus\Gamma_3^{-}(2)$, as shown in Fig.~\ref{fig:method}\textbf{c}. Within the Landau framework, we therefore only need to consider these four irreps when generating candidate magnetic structures \cite{magstr3D}.

All four irreps at $\Gamma$ have unit multiplicity ($n_i=1$). The remaining configurational freedom arises solely from multidimensional irreps ($j>1$). For $\Gamma_2^{+}(1)$ and $\Gamma_2^{-}(1)$ ($n_i=1$, $j=1$), the magnetic structures are uniquely determined by their symmetry-adapted basis vectors (Fig.~\ref{fig:method}\textbf{d}). For $\Gamma_3^{+}(2)$ and $\Gamma_3^{-}(2)$ ($n_i=1$, $j=2$), however, the relative weights of the two basis vectors within each irrep remain undetermined. Different choices of these weights can lead to magnetic structures with different magnetic symmetries. We constrain this continuous freedom by selecting the irrep-compatible maximal magnetic subgroups \cite{magstr3D}. For example, $\Gamma_3^{+}(2)$ admits two maximal MSGs, $C2'/m'$ and $C2/m$. Each selects a distinct combination of the two basis vectors, yielding a candidate magnetic structure (Fig.~\ref{fig:method}\textbf{e}). In this way, our theoretical framework reduces the continuous space of magnetic configurations at $\Gamma$ to only six candidate magnetic structures.

We follow the same procedure for the other two high-symmetry propagation vectors, $\mathrm{M}(1/2,0)$ and $\mathrm{K}(1/3,1/3)$ (Fig.~\ref{fig:method}\textbf{b}). At these two points, some irreps occur more than once ($n_i>1$). In this case, different linear combinations of the basis-vector sets associated with the same irrep can give rise to different magnetic structures with the same MSG. To constrain this additional freedom, we employ the high-symmetry-direction approximation, selecting basis-vector combinations whose magnetic moments lie along high-symmetry crystallographic directions \cite{magstr3D}. We thus obtain six candidate magnetic structures at $\mathrm{M}$ and eight at $\mathrm{K}$ (Fig.~\ref{fig:method}\textbf{f}). The high-symmetry directions considered for the six crystal
systems of 2D materials are listed in Table~S3, and the
detailed construction procedures are described in Sec.~I~C
of the Supplementary Information~\cite{SM}.

In total, our theoretical framework generates 20 candidate magnetic structures for the MnPSe$_3$ monolayer, including 3 FM configurations, 9 collinear AFM configurations (N\'eel, zigzag and stripy), and 8 noncollinear AFM configurations. All 20 candidate magnetic structures are
shown in Table~S4 of the Supplementary Information~\cite{SM}. Among these candidates, two N\'eel AFM structures belong to $\Gamma_3^{-}(2)$ and have different in-plane magnetic-moment orientations, corresponding to MSGs $C2/m'$ (No.~12.61) and $C2'/m$ (No.~12.60). Both structures are consistent with the experimentally reported N\'eel order and easy-plane character. The precise in-plane orientation of the N\'eel vector, however, is sensitive to local strain and can vary across the same monolayer \cite{MnPSe3}. These 20 candidate magnetic structures serve as inputs for the subsequent first-principles total-energy calculations.
 
\subsection{First-principles calculations}

We subsequently calculate the total energies of the 20 candidate magnetic structures generated for MnPSe$_3$ using spin-polarized GGA+SOC+$U$ calculations. The material-specific Hubbard parameter $U_{\mathrm{lr}}$ is determined using the widely adopted linear-response approach \cite{lr-1,lr-2}. To assess the robustness of the predicted magnetic ground state against the choice of Hubbard $U$, we also perform calculations at three different $U$ values: $U=0$, $U_{\mathrm{lr}}/2$ and $U_{\mathrm{lr}}$. At each $U$, the candidate magnetic structures are ranked according to their total energies, with the lowest-energy structure identified as the predicted magnetic ground state. We adopt the same three-$U$ calculation protocol for all materials investigated below. Full computational details are provided in Sec.~II~A
of the Supplementary Information~\cite{SM}.

For the MnPSe$_3$ monolayer, all three Hubbard $U$ values yield an in-plane N\'eel AFM ground state belonging to $\Gamma_3^{-}$ and MSG $C2/m^\prime$ (No. 12.61). The magnetic moments in the ground state are aligned
along $[1\bar{1}0]$, while the configuration with
moments along $[110]$ lies only 58.6~$\mu$eV per Mn
atom higher in energy (Sec.~II~B of the Supplementary
Information~\cite{SM}). Interestingly, spatially resolved second-harmonic generation measurements reveal different N\'eel-vector orientations across the same monolayer, and strain experiments demonstrate that the N\'eel vector can be rotated by changing the direction of the applied strain \cite{MnPSe3}. The small energy difference between the two calculated magnetic structures provides a natural explanation for the experimentally observed sensitivity of the N\'eel-vector orientation to strain.


\subsection{Comparison with experimental results}

To assess the performance of our theoretical framework for 2D materials, we compare our predictions with available experimental results. To the best of our knowledge, magnetic ordering patterns have been experimentally reported for only 34 2D materials. Determining the orientation of magnetic moments is even more challenging because of the weak magnetic diffraction signals from atomically thin samples. Optical and transport measurements often provide only partial constraints on moment orientations. For only 19 of these materials, experiments have established both the magnetic ordering pattern and the preferred moment orientation (in-plane or out-of-plane). For the remaining 15 materials, experimental information is limited to the magnetic ordering pattern.

For all 19 materials with both types of experimental information, our generated candidate sets contain magnetic structures consistent with the observed ordering patterns and moment orientations. Among the other 15 materials, two exhibit incommensurate magnetic order and one has a propagation vector away from the high-symmetry points of the Brillouin zone. These three cases lie outside the scope of our present framework. For the remaining 12 materials, our candidate sets contain all the experimentally reported magnetic ordering patterns.

Subsequent first-principles total-energy calculations correctly reproduce both the magnetic ordering pattern and the preferred moment orientation for 17 of the 19 materials. For the other two materials, the predicted magnetic ordering patterns agree with experiments, but the preferred moment orientations differ. For the 12 materials without experimental information on moment orientation considered in our framework, the calculated magnetic ordering patterns agree with experiments in 10 cases. The predicted moment orientations in these materials remain
to be verified experimentally. The complete material list,
experimental references and detailed comparisons are
provided in Table~S5 of the Supplementary
Information~\cite{SM}.



\subsection{Database construction}
\begin{figure}[htbp]
\centering
\includegraphics[width=0.5\textwidth]{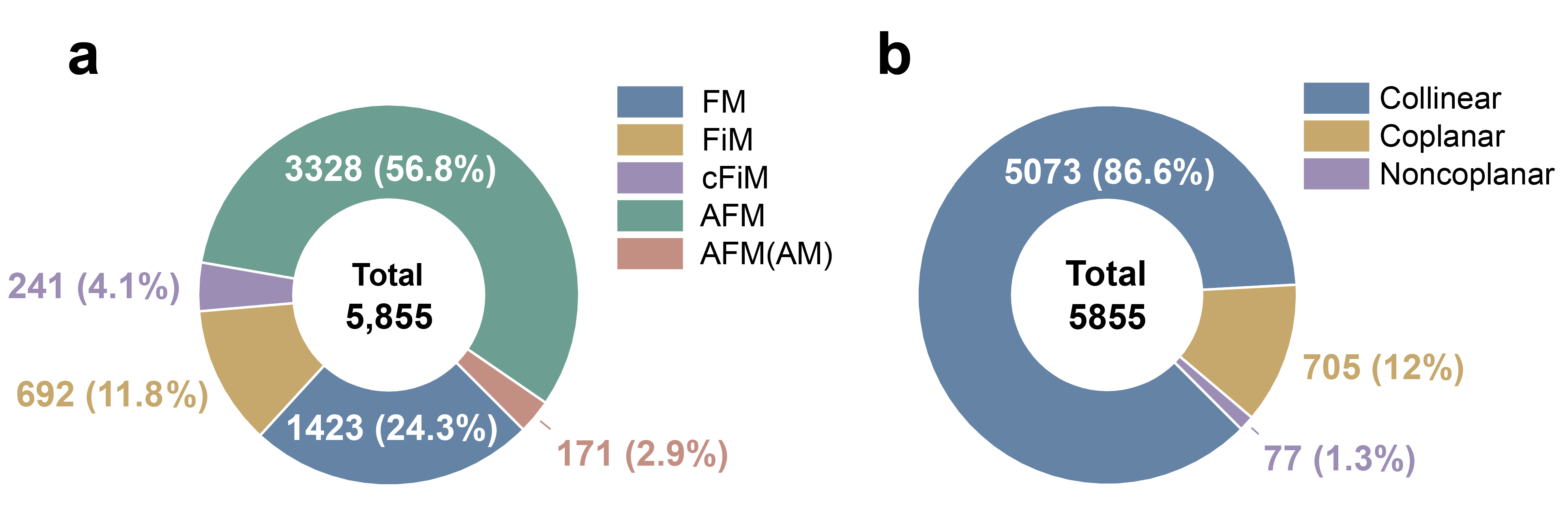}
\caption{\textbf{Magnetic structure distributions in MSD2D.}
\textbf{a}, Distribution of magnetic orders. Here, cFiM and AM
denote compensated ferrimagnetism and altermagnetism,
respectively.
\textbf{b}, Distribution of collinear, coplanar noncollinear
and noncoplanar magnetic structures. Labels show material
counts and percentages.}
\label{fig:workflow}
\end{figure}

We then apply the above theoretical framework to large-scale magnetic structure prediction. We collect 38,245 2D crystal structures from C2DB, MC2D, 2DMatPedia, JARVIS and BiDB \cite{C2DB,MC2D,2DMatPedia,JARVIS,BiDB}. We first exclude 11,102 structures that either lack $d$-electron elements or contain $f$-electron elements, as localized $f$-electron states are difficult to describe accurately within density functional theory \cite{DMFT}. 
We further exclude 7,328 structures identified as unstable based on the stability information available in the source databases, leaving 19,815 crystal structures for magnetic structure prediction. The detailed screening criteria for each source database
are described in Sec.~IV~A of the Supplementary
Information~\cite{SM}.

For these 19,815 crystal structures, our symmetry-aided theoretical framework generates approximately 30 candidate magnetic structures per material on average. Subsequent high-throughput first-principles calculations at three Hubbard $U$ values ($U=0$, $U_{\mathrm{lr}}/2$ and $U_{\mathrm{lr}}$) identify 5,855 magnetic materials.

Based on these results, we establish the magnetic structures database for 2D materials (MSD2D). To our knowledge, this constitutes the largest magnetic structure database for 2D materials reported to date. Freely accessible at \url{https://magdatabase.nju.edu.cn}, MSD2D provides parent crystal structures, explicit magnetic structures, magnetic propagation vectors, magnetic space groups, magCIF files, material-specific Hubbard parameters, relative energies and electronic band structures.


In addition to the predicted magnetic ground states, MSD2D retains magnetic structures within $30\,\mu\mathrm{eV}$ per magnetic atom of the lowest-energy state at each Hubbard $U$ value as near-degenerate states. Materials with such competing magnetic structures are particularly promising for exploring external control of magnetism, as small energy differences may facilitate switching between distinct magnetic configurations, as demonstrated in Mn$_3$Sn under an external magnetic field \cite{Mn3Sn-field}.

The distribution of magnetic orders in MSD2D differs considerably from that in our 3D magnetic structure database \cite{magstr3D}. FM materials account for 24.3\% of MSD2D, nearly twice the 3D fraction of 12.3\%, whereas AFM materials account for 59.8\%, compared with 75.0\% in the 3D database (Fig.~\ref{fig:workflow}\textbf{a}). Magnetic structures with $\mathbf{q}=0$ are also more prevalent in 2D, occurring in 3,239 materials (55.3\%), compared with 36.4\% in the 3D database. The fraction of collinear magnetic structures, however, is similar in the two databases, accounting for 86.6\% in 2D and 84.2\% in 3D. The remaining 2D magnetic structures comprise 705 coplanar noncollinear and 77 noncoplanar magnetic orders (Fig.~\ref{fig:workflow}\textbf{b}).

\begin{figure}[htbp]
\centering
\includegraphics[width=0.5\textwidth]{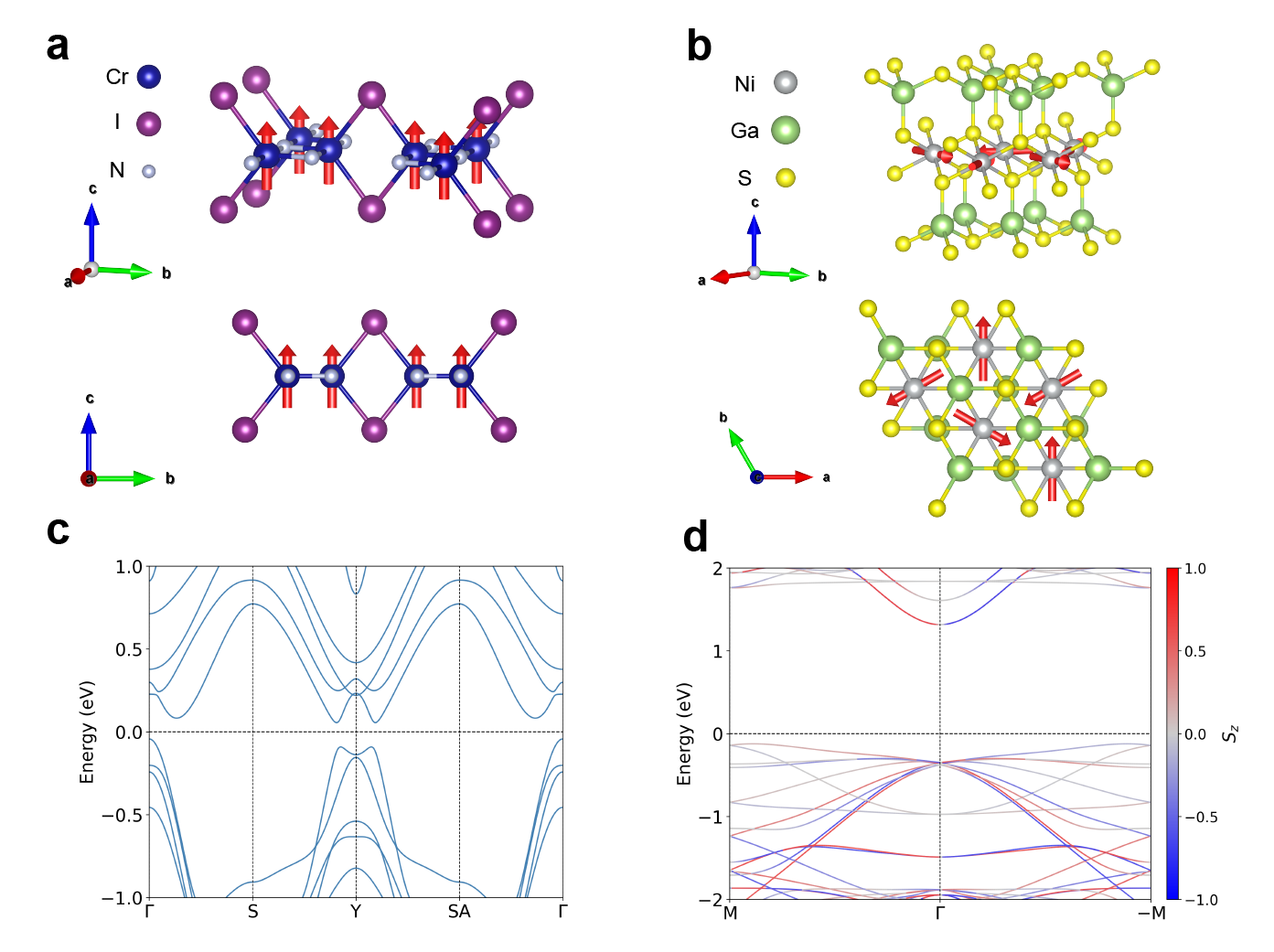}
\caption{\textbf{Magnetic structures and electronic band structures of representative functional 2D magnets.}
\textbf{a--b}, Magnetic structures of the Chern insulator CrIN (\textbf{a}), $f$-wave magnet  NiGa$_2$S$_4$ (\textbf{b}). Red arrows indicate magnetic moments.
\textbf{c--d}, Corresponding electronic band structures. The colour scale in \textbf{d} denotes the spin projection $S_z$. }
\label{fig:3}
\end{figure}

\section*{From magnetic order to functional properties}

The availability of explicit magnetic structures for thousands 
of 2D materials enables systematic investigations of physical 
properties that depend critically on magnetic order and its 
symmetry. Here we demonstrate the utility of MSD2D by systematically searching for magnetic 
topological materials and unconventional magnetism.

\textbf{Magnetic topology.} 
Magnetic topological materials provide a platform for exploring the interplay between magnetic order and electronic topology \cite{magtopo1,magtopo2,magtopo-high}. 2D Chern insulators exhibit the quantum
anomalous Hall (QAH) effect, characterized by quantized
Hall conductance and chiral edge transport without an
external magnetic field, offering prospects for
low-dissipation electronics~\cite{magtopo3,QAH-1,QAH-2}. Intrinsic 2D magnets with sizeable QAH gaps are therefore important targets for materials discovery. Beyond insulating phases, magnetic topological semimetals exhibit distinctive boundary states and transport responses \cite{wyel,wyel-review,Co3Sn2S2-1,Co3Sn2S2-2}, further broadening the scope of magnetic topological materials. High-throughput searches based on topological quantum chemistry and symmetry indicators have identified thousands of nonmagnetic 3D topological candidates \cite{3Dtopo-1,3Dtopo-2,3Dtopo-3}. Extending these searches to 2D magnets requires knowledge of their microscopic magnetic structures, which determine the magnetic symmetries and strongly influence the electronic band topology. The explicit magnetic structures provided by MSD2D enable such systematic searches.

We identify 185 magnetic topological insulating phases and
341 magnetic topological semimetallic phases. Among the
insulating phases, 175 materials are identified as Chern
insulator candidates, including 16 with global band gaps
exceeding 20~meV. These 16 Chern insulator candidates are
listed in Table~S9 of the Supplementary Information~\cite{SM}.
The complete list of topologically nontrivial magnetic
structures and their corresponding topological classifications
is provided in Table~S10 of the Supplementary Information~\cite{SM}.

We use CrIN monolayer from C2DB \cite{C2DB} as an example of a 2D Chern insulator. Its parent crystal has space group $Cmmm$ (No. 65), and its predicted magnetic ground state is an out-of-plane ferromagnet described by irrep $\Gamma_2^{+}$ and MSG $Cm'm'm$ (No. 65.485) (Fig.~\ref{fig:3}\textbf{a}). The electronic structure exhibits an indirect gap of 0.10~eV and a direct gap of 0.25~eV, with band inversion involving Cr $d$ and I $p$ orbitals at high-symmetry momenta (Fig.~\ref{fig:3}\textbf{c}). Wilson-loop calculations give $C=1$, and the anomalous Hall conductance exhibits a quantized plateau of $e^2/h$ within the bulk gap. The calculated edge spectrum further shows a chiral edge state. The Wilson-loop spectra, anomalous Hall conductance
and edge spectra are provided in Sec.~V~A~2
(Fig.~S1) of the Supplementary Information~\cite{SM}.

\textbf{Unconventional magnetism.}
Unconventional magnets with nonrelativistic spin splitting offer prospects for spin-polarized transport without net magnetization and the associated stray fields \cite{altermagnet1,altermagnet2,unconventional1}. Such spin splitting occurs not only in collinear altermagnets but also in noncollinear magnetic orders, including odd-parity magnets \cite{p-wave}, coplanar even-parity magnets \cite{coplanareven} and hybrid-parity magnets \cite{hybrid-parity,surface-unconventional}. Systematic searches across these classes therefore require consideration of both collinear and noncollinear magnetic orders. By providing their explicit magnetic structures and symmetries, MSD2D enables a systematic search for these unconventional magnets.

We identify 507 unconventional magnets in our MSD2D. Odd-parity magnets constitute the largest class, with 296 materials, followed by 195 even-parity magnets, comprising 171 altermagnets and 24 noncollinear magnets. The remaining 16 materials exhibit hybrid parity, with different spin components having opposite parities under momentum reversal. Within the odd-parity class, $f$-wave magnets outnumber $p$-wave magnets, with 209 and 87 materials, respectively. 
The classification of the 507 unconventional magnets and
their complete list are provided in Tables~S11 and S12 of the
Supplementary Information~\cite{SM}, respectively.
For $f$-wave spin splitting, the lowest-order nonzero terms in the momentum expansion around the Brillouin-zone center are third order, requiring symmetries that forbid all lower-order terms. In our database, most magnets satisfying these conditions exhibit $120^\circ$ coplanar magnetic structures with propagation vector $\mathbf{q}=\mathrm{K}(1/3,1/3)$ in trigonal and hexagonal systems. In these materials, the combined spin-rotation and time-reversal symmetry $U_{2z}T$ excludes even-order terms, while the retained $C_3$ symmetry of the K-point little group forbids linear terms. The lowest-order allowed terms are therefore third order in momentum, corresponding to $f$-wave spin splitting.

We use NiGa$_2$S$_4$ monolayer from C2DB \cite{C2DB} as an example of a 2D $f$-wave magnet. Its parent crystal has space group $P\bar{3}m1$ (No.~164), and the predicted magnetic ground state is a coplanar chiral AFM with $\mathbf{q}=(1/3,1/3)$ (Fig.~\ref{fig:3}\textbf{b}). Without SOC, the band spin polarization is constrained to the axis normal to the spin plane. Three symmetry-related mirrors, each combined with a spin rotation that reverses this spin polarization, impose three nodal lines through $\Gamma$. The calculated bands exhibit a large $f$-wave spin splitting near the Fermi level, with the spin branches exchanging their energy ordering on opposite sides of $\Gamma$ along $\pm\mathrm{M}-\Gamma$ (Fig.~\ref{fig:3}\textbf{d}). 

\section*{Outlook}
MSD2D can assist experimental investigations of magnetic
order in 2D materials. The predicted magnetic structures and their relative energies narrow the range of candidates to be tested. For each candidate, its MSG constrains the allowed linear and nonlinear optical response tensors and their dependence on light polarization. Comparing polarization-dependent optical measurements with these symmetry constraints can help distinguish competing candidates and determine the magnetic structure. Comparisons between calculated band structures and angle-resolved photoemission spectroscopy measurements can provide complementary evidence. Beyond identifying magnetic structures, the near-degenerate states retained in MSD2D provide starting points for investigating changes in magnetic order under external fields or strain, including magnetic switching and its microscopic mechanisms. By connecting magnetic structure prediction with experimental characterization and control, MSD2D can advance our understanding of 2D magnetism and guide the discovery of functional magnetic materials.

\section*{Acknowledgements}
This work was financially supported by the National Key R\&D Program of China (Grants No. 2025YFA1411301, No. 2025YFA1411302, and No. 2022YFA1403601), the National Natural Science Foundation of China (Grants No. 12188101, No. 12574066, No. 12474233 and No. 12334007), Innovation Program for Quantum Science and Technology (Grant No. 2021ZD0301902), Quantum Science and Technology-National Science and Technology Major Project (No. 2024ZD0300101), Natural Science Foundation of Jiangsu Province (No. BK20233001, No. BK20243011), Fundamental and Interdisciplinary Disciplines Breakthrough Plan of the Ministry of Education of China (No. JYB2025XDXM411), and the Fundamental Research Funds for the Central Universities (No. KG202501). This work has been supported by the New Cornerstone Science Foundation.

\newpage

\bibliographystyle{aps}
\bibliography{Mstr}


\end{document}